\documentclass[pdflatex,sn-nature]{sn-jnl}
\usepackage{graphicx}%
\usepackage{multirow}%
\usepackage{amsmath,amssymb,amsfonts}%
\usepackage{amsthm}%
\usepackage{mathrsfs}%
\usepackage[title]{appendix}%
\usepackage{xcolor}%
\usepackage{textcomp}%
\usepackage{manyfoot}%
\usepackage{booktabs}%
\usepackage{array}%
\theoremstyle{thmstyleone}%
\theoremstyle{thmstyletwo}%

\theoremstyle{thmstylethree}%

\begin{document}

\title[What machine learning contributes to quantum computing]{What machine learning contributes to quantum computing}


\author*[1]{\fnm{Yanjun} \sur{Ji}}\email{y.ji@fz-juelich.de}

\author[1,2]{\fnm{Dennis} \sur{Willsch}}

\author[3]{\fnm{Marco}\sur{Roth}}

\author[4]{\fnm{David A.} \sur{Kreplin}}

\author[1,5]{\fnm{Kristel} \sur{Michielsen}}

\affil*[1]{\orgdiv{Jülich Supercomputing Centre}, \orgname{Forschungszentrum Jülich}, \orgaddress{\street{Wilhelm-Johnen-Straße}, \city{Jülich}, \postcode{52425}, \state{North Rhine-Westphalia}, \country{Germany}}}

\affil[2]{\orgname{FH Aachen University of Applied Sciences}, \orgaddress{\street{Bayernallee 11}, \city{Aachen}, \postcode{52066}, \state{North Rhine-Westphalia}, \country{Germany}}}

\affil[3]{\orgdiv{flaQship}, \orgname{Fraunhofer Institute for Industrial Engineering IAO}, \orgaddress{\street{Nobelstr. 12}, \city{Stuttgart}, \postcode{70569}, \state{Baden-Wuerttemberg}, \country{Germany}}}

\affil[4]{\orgname{Heilbronn University of Applied Sciences}, \orgaddress{\street{Max-Planck-Straße 39}, \city{Heilbronn}, \postcode{74081}, \state{Baden-Wuerttemberg}, \country{Germany}}}

\affil[5]{\orgdiv{Faculty of Mathematics and Natural Sciences}, \orgname{University of Cologne}, \orgaddress{\street{Albertus-Magnus-Platz}, \city{K\"oln}, \postcode{50923}, \state{North Rhine-Westphalia}, \country{Germany}}}

\abstract{The field of machine learning has developed methods that use data to guide search and decisions. The field of quantum computing faces search and decision problems in designing circuits, operating devices and interpreting measurements. This review connects the two fields by examining when machine learning can make a quantum computation more reliable or less costly. To go beyond the descriptive summaries that large language models (LLMs) can readily produce, we examine whether reported gains come from better information or from better use of the same information. We find that some learned rules have interpreted the same experimental data more accurately than competitive conventional methods, although the overall benefit of machine learning often remains uncertain because many comparisons omit costs or stronger alternatives. Machine learning can approach the accuracy limit set by the available information, but raising this limit takes better information or a change to the computation. Looking ahead, we explore quantum computations designed not only to solve the problem at hand but also to inform later computations and to run reliably with less information.}
  
\maketitle

\section{Introduction}\label{sec:intro}

Engineers often simulate a machine before they build it. A quantum computer strains this approach, because some of the dynamics it is designed to exploit can be difficult to simulate classically~\cite{feynman1982simulating,lloyd1996universal}. Yet many decisions in building and operating one need far less than a complete prediction. Algebraic identities can establish that a shorter quantum circuit performs the same computation~\cite{xu2022quartz}, and measurements at a few selected settings can reveal whether a qubit needs recalibration~\cite{kelly2018physical}. The harder task is often to find an improvement. From a circuit of just 58 gates, verified rewrite rules lead to about 162 million equivalent circuits in at most seven steps~\cite{li2024quarl}. Classical machine learning~\cite{jordan2015machine,lecun2015deep,Sutton2018}, which we call \emph{learning} throughout, can guide such searches by using data to train predictive models or decision rules.

\begin{figure}[tp]
\centering
\includegraphics[width=\textwidth]{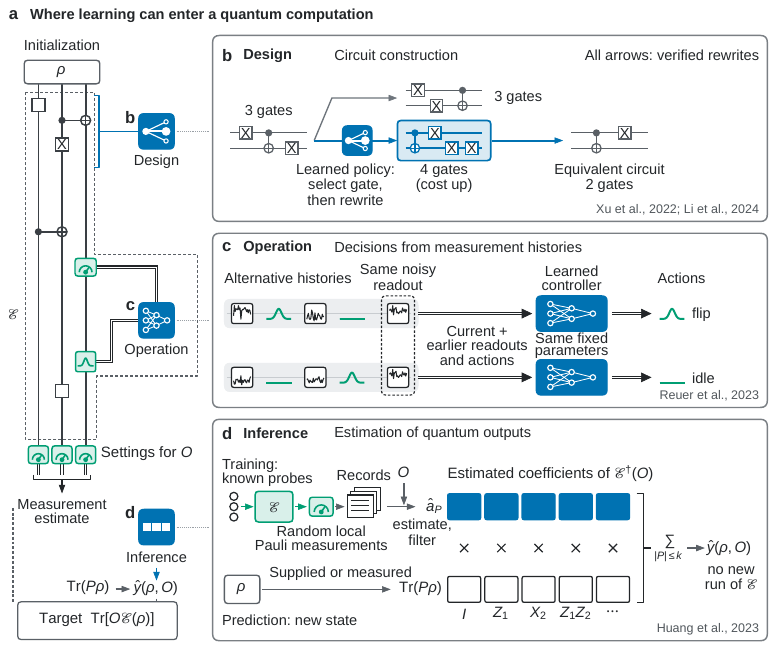}
\caption{\textbf{Where machine learning can enter a quantum computation.} Our schematic illustration presents examples of design (\textbf{b}), operation (\textbf{c}) and inference (\textbf{d}) from separate studies.
\textbf{a,} Time runs downwards from preparation of $\rho$ through gates and feedback to final measurement. The channel $\mathcal{E}$ inside the dashed boundary averages over internal outcomes for a fixed control rule and initial controller state. Direct measurement and the predictor in \textbf{d} both estimate $\mathrm{Tr}[O\mathcal{E}(\rho)]$ for observable $O$.
\textbf{b,} Each arrow denotes a verified rewrite~\cite{xu2022quartz}. All four circuits shown implement the same unitary. A learned policy selects a gate and then a rewrite~\cite{li2024quarl}. Increasing the gate count from three to four allows two $X$ gates to cancel, leaving two gates. Conventional search can also follow this route, so the reduction alone does not establish an advantage for learning.
\textbf{c,} During qubit initialization, a learned controller chooses among three actions (flip, idle or terminate)~\cite{reuer2023realizing}. For identical current readouts, a controller with fixed parameters can assign different action probabilities depending on earlier readouts and actions. The histories and actions shown are illustrative.
\textbf{d,} Probe measurements can be reused to predict selected output expectation values without applying the process $\mathcal{E}$ to each new input~\cite{huang2023}. The predictor $\hat y(\rho,O)=\sum_{|P|\leq k}\hat a_P\mathrm{Tr}(P\rho)$ combines estimated Pauli coefficients $\hat a_P$ of $\mathcal{E}^\dagger(O)$ with local expectation values of the new input $\rho$. These input expectations can be supplied or measured. Here $|P|$ counts non-identity factors and $k=2$ illustrates a cutoff. The mean-squared error bound in Section~\ref{sec:infer_quantum_outputs} assumes exact input expectations and averages over input states. It gives no guarantee for an individual prediction. Estimating the input expectations from finite samples introduces additional uncertainty. Blue denotes learned components and choices, green quantum operations and acquisition, and grey supplied structure and records.}
\label{fig:learning-use}
\end{figure}

Learning plays three roles in a quantum computation, which differ in the part of the process that is reused (Fig.~\ref{fig:learning-use}). In \emph{design}, it guides the search for a circuit~\cite{li2024quarl} or an error-correcting code~\cite{olle2024}, and the verified design no longer requires the model that found it. In \emph{operation}, the learned rule often stays in use and acts on fresh measurements, such as the readouts that tell a controller whether to flip a qubit during initialization~\cite{reuer2023realizing}. In \emph{inference}, a model trained on earlier measurements can sometimes replace new experiments. For a fixed quantum process, such a model can predict selected output expectation values for a new input state from local information about that state~\cite{huang2023}.

A quantum memory shows why the gains from learning can be difficult to judge. Repeated checks protect the stored information, and their outcomes can guide both the correction of errors~\cite{bausch2024learning} and the calibration of the device~\cite{sivak2026}. As protection improves, the memory fails less often, and more trials are needed to estimate this logical error rate to a given relative precision. On Google's Willow processor, reinforcement learning therefore tuned the controls to reduce a more frequent signal~\cite{sivak2026}, the detection events that occur when check outcomes violate a relation expected in the absence of faults. Fewer events could mean that fewer errors occurred or that more of them escaped detection. Direct measurement of the logical error rate in separate trials resolved this ambiguity, showing a further reduction of about 20\% after conventional calibration and expert tuning.

The trials confirmed the improvement but left open whether another optimizer could have matched it with the same information and resources. We therefore ask three questions of each reported gain. Does the result meet the requirements of the task (\emph{validity})? Does learning outperform competitive alternatives once all resources are counted (\emph{computational benefit})? Does the gain come from better information, from better use of the same information or from both (\emph{attribution})?

Recent reviews and perspectives cover artificial intelligence across quantum technologies~\cite{krenn2023,acampora2025quantum,alexeev2025artificial,chen2026when,tomasev2026}, reinforcement learning~\cite{bukov2026reinforcement}, quantum and quantum-inspired deep learning~\cite{ji2026quantumdeep}, representations of quantum systems~\cite{du2026} and the design of physics experiments~\cite{klimesch2026designing}. A review of 112 evaluative studies concluded that the field is limited mainly by incomplete evidence, including on classical cost, and not by an absence of benefit~\cite{singh2026roadmap}. We complement these reviews with a critical synthesis that goes beyond the literature summaries now readily produced by large language models (LLMs). We examine which comparisons can separate the contribution of a learned rule from that of the information it receives. Where information is missing, we ask whether a different measurement can supply it or a change to the computation can make it unnecessary.

We focus on gate-based quantum computation~\cite{barenco1995elementary}, with further examples from quantum annealing~\cite{kadowaki1998quantum,albash2018adiabatic}. Quantum algorithms for machine learning lie outside our scope, as do hardware fabrication, sensing and communication. Our examples illustrate how the evidence for learning can be assessed and were not selected by a systematic search. Section~\ref{sec:learning_from_struc_and_data} examines the limits of learning and defines the three criteria, which we then apply to design (Section~\ref{sec:design_quantum_comput}), operation (Section~\ref{sec:operat_and_protec_comput}) and inference (Section~\ref{sec:infer_quantum_outputs}). Section~\ref{sec:computati_benefit_of_learn} compares the evidence across these roles, and Section~\ref{sec:outlook} explores quantum computations designed to inform later computations and to run reliably with less information.

\section{Learning from structure and data}\label{sec:learning_from_struc_and_data}

\subsection{Information and the limits of learning}

Learning is useful where known rules leave a choice open and data can guide it. Circuit optimization shows such a choice. Algebraic identities certify that a rewrite preserves the unitary operation up to a global phase, but they leave the choice among verified rewrites to a conventional search algorithm or a learned policy~\cite{xu2022quartz,li2024quarl}. Quantum error correction~\cite{terhal2015quantum} poses a similar problem. Pauli errors with the same stabilizer check outcomes, known as the error syndrome, can require different corrections, and data on their relative likelihood can guide the choice.

The first limit is the cost of computation, which data can sometimes ease. Even with a complete description of a quantum circuit and its input, estimating a measurement probability for a single qubit is believed to be intractable for classical computers in the worst case~\cite{huang2021power}. Yet a classical model trained on examples from the same circuit can sometimes predict this probability with small average error on new inputs drawn from the same distribution~\cite{huang2021power}.

The second limit is missing information, which more data of the same kind cannot supply. Consider two spins in a magnetic field $h$ with Hamiltonian $H(h)=-Z_1Z_2-h(Z_1+Z_2)$. A Bell measurement reveals the value of $Z_1Z_2$, which determines the energy at zero field. For $h\neq0$, the states $|00\rangle$ and $|11\rangle$ have different energies but identical Bell measurement statistics. No learning method can distinguish the two states from these outcomes alone, regardless of sample size, whereas a single measurement of $Z$ on either spin suffices. Progress then depends on a different measurement or on further prior knowledge, not on a better learner. The same limit arises in real devices. Some parameters of the Pauli noise on a controlled-NOT gate can remain unidentifiable when state-preparation and measurement errors are unknown~\cite{chen2023learnability}.

The third limit is the cost of extracting information that a quantum state already contains. Consider predicting the magnitude of the expectation value of a Pauli observable that is specified only after the measurements. For certain joint distributions of the unknown $n$-qubit state and the observable, the number of copies needed grows exponentially with $n$ if each copy is measured separately, regardless of the classical processing~\cite{huang2022quantum}. By contrast, a constant number suffices at fixed accuracy and confidence if the copies are measured jointly in pairs~\cite{huang2022quantum}.

\subsection{From validity to computational benefit}\label{sec:validity}

Overcoming these limits does not guarantee a gain. Critical studies of machine learning have shown that comparisons with weak baselines can overstate the benefits of a new method~\cite{mcgreivy2024weak} and that changing several factors at once can obscure the source of an improvement~\cite{lipton2019troubling}. The three questions raised in Section~\ref{sec:intro} therefore serve as our criteria. The first concerns \emph{validity}, which means that a result meets the requirements of the task. Verification can show that a circuit rewrite preserves the computation (Fig.~\ref{fig:learning-use}b), but not that learning improves the search. The other two criteria presuppose a valid result.

The second criterion is \emph{computational benefit}, which means that the complete procedure outperforms a competitive alternative on the same task at comparable cost or matches its performance at lower cost. Competitive alternatives include the strongest known methods for the task, whether conventional or learned. Conventional methods follow prescribed rules, whereas learned ones train a model or decision rule on data. The boundary is not sharp, because conventional methods can also use parameters fitted to data. We therefore classify components rather than whole methods. The cost of a learned method includes training and depends on how often the model and its outputs are reused. The circuit optimizer Quarl~\cite{li2024quarl}, for example, was pretrained for eight hours per gate set on four graphics processors and then allotted six hours on one such processor to optimize each circuit.

The third criterion is \emph{attribution}, which means identifying the source of a gain, in particular whether it comes from better information, from better use of the same information or from both. Information here includes prior knowledge, such as a known symmetry. In qubit readout, for example, comparing classifiers that infer the qubit state from the same voltage traces helps isolate the contribution of the learned rule~\cite{magesan2015}, whereas applying one classifier to different measurements shows the value of the data. If the rule and the data both change, comparing all four combinations reveals whether the benefit of changing the rule depends on the data~\cite{varbanov2025neural}. In feedback control, a controller's actions change later observations, so each controller is assessed on the record it generates, given the same initial information and resources. In design, where the problem is often fully specified, attribution asks which part of the search produced the gain.

\section{Designing quantum computations}\label{sec:design_quantum_comput}

Learning can guide the search for efficient circuits and protocols, and the validity of a design can often be checked independently of the search that produced it. The open questions therefore usually concern computational benefit and attribution.

\subsection{Circuit and protocol design}

Circuit synthesis seeks a sequence of available gates that implements a target unitary. For generic unitaries, quantum Shannon decomposition already needs fewer than twice as many controlled-NOT (CNOT) gates as the theoretical lower bound, given unrestricted connectivity and no auxiliary qubits~\cite{shende2006synthesis}. Structured targets can admit much shorter circuits, and learning can help find them. For 92.6\% of 3,100 unseen three-qubit targets built from the available gates, a diffusion model~\cite{ho2020denoising} found valid circuits among 1,024 candidates each~\cite{fuerrutter2024}.

With noisy gates, a shorter circuit can be preferable even if it only approximates the target unitary. The diffusion model genQC2~\cite{fuerrutter2026synthesis} used fewer gates on average than quantum Shannon decomposition~\cite{shende2006synthesis} and two numerical methods for three- to five-qubit targets constructed from at most 16 gates. Its best circuits approximated the targets less accurately on average in noiseless simulations, but with depolarizing noise after each gate, their lower exposure to noise outweighed this disadvantage above a noise level that depended on the competing method. The sampling budgets differed, however, and training genQC2 took about 700 graphics-processor hours.

Learning can also reduce the number of trials needed to find a good protocol. In quantum annealing, Bayesian optimization~\cite{garnett2023bayesian} can choose the schedule, i.e., the time dependence of the Hamiltonian~\cite{finzgar2024schedules}. In simulations of a $p$-spin model with 15 spins and four schedule parameters~\cite{finzgar2024schedules}, it achieved higher ground-state fidelity than the conventional optimizer simultaneous perturbation stochastic approximation (SPSA)~\cite{spall1992multivariate} after roughly 50--200 evaluations, but the two performed similarly at larger budgets. Total computational costs were not compared. Both optimizers used the fidelity as feedback, which requires knowledge of the ground state. With measured energies as feedback, Bayesian optimization could still improve on a linear schedule, but the gain depended on the form of the schedule and on how the energies were averaged.

Transfer learning~\cite{pan2010survey} can reuse parameters optimized for one problem to solve another, potentially avoiding repeated optimization at the cost of additional sampling. In simulations of the quantum approximate optimization algorithm (QAOA)~\cite{farhi2014quantum} with ten layers, parameters optimized for one 12-qubit bin-packing instance were transferred to five random 18-qubit weighted maximum-cut instances~\cite{montanez2025transfer}. Observing an optimal solution with 99\% probability then required an estimated 41 samples on average, compared with 28 after optimizing each instance separately. Transfer, in turn, avoids the cost of optimizing each instance, which these numbers do not include.

Learning-driven annealing uses patterns shared by sampled spin configurations to modify the problem Hamiltonian between runs~\cite{schulz2025lda}. On all ten 5,580-qubit spin-glass instances, this quantum--classical solver reached the lowest energies among the methods compared, whereas simulated annealing alone matched these energies on two instances in 24-hour runs. Replacing quantum sampling with simulated annealing after initialization also reproduced all ten energies. Both versions retained the adaptive updates and the quantum-generated initial states, whose individual contributions remain to be determined.

\subsection{Compilation for quantum hardware}

Before a circuit runs, a compiler translates it into operations available on a processor~\cite{chong2017programming}, often through verified rewrites that reduce the number of gates (Fig.~\ref{fig:learning-use}b). The optimizer Quartz~\cite{xu2022quartz} searches these rewrites using circuit cost, whereas Quarl~\cite{li2024quarl} uses reinforcement learning to select each rewrite and its location. With the same gate set and rewrite rules, Quarl used fewer gates than Quartz on all 26 benchmarks~\cite{li2024quarl}, six of which had been used in its pretraining. The conventional search GUOQ~\cite{xu2025guoq} combines rewrites with approximate resynthesis of subcircuits. With a one-hour limit per run and an additional graphics processor for Quarl, GUOQ reduced two-qubit gate counts by 28\% on average for the IBM Eagle gate set, compared with 18\% for Quarl~\cite{xu2025guoq}. Both the search and the transformations matter. Pretraining lowered Quarl's gate counts on three unseen circuits~\cite{li2024quarl}, whereas resynthesis accounted for most of GUOQ's reduction on the IBMQ20 gate set~\cite{xu2025guoq}.

\begin{figure}[!tp]
\centering
\includegraphics[width=\textwidth]{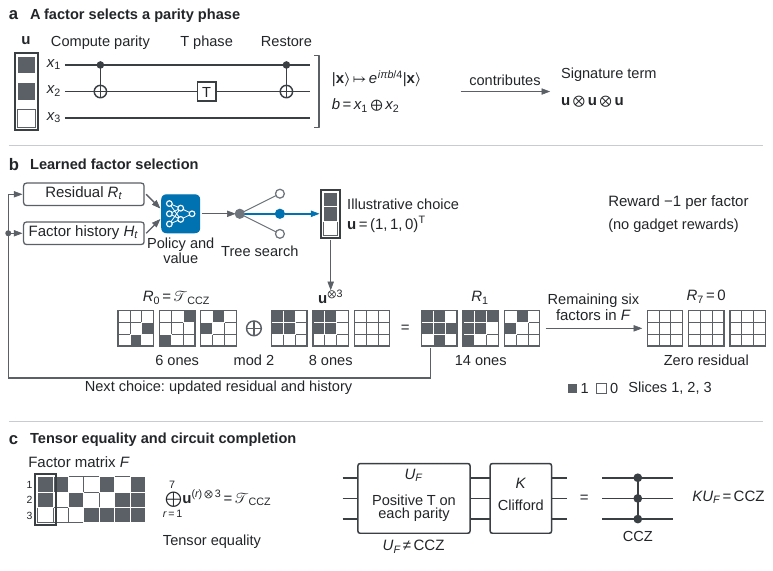}
\caption{\textbf{Learned factor selection and Clifford completion.} Our schematic illustrates AlphaTensor-Quantum~\cite{ruiz2025} with an exact worked example. Blue denotes learned guidance. \textbf{a,} The vector $\mathbf u=(1,1,0)^{\mathsf T}$ selects $x_1\oplus x_2$. A controlled-NOT (CNOT) gate computes this parity, a T gate applies the phase and a second CNOT restores the bits. This contributes $\mathbf u^{\otimes 3}$ to the signature. \textbf{b,} A neural network uses the residual $R_t$ and previous factors $H_t$ to guide successive choices with fixed network parameters. Each factor earns $-1$, with no gadget rewards. Each slice fixes the third tensor index. Rows and columns give the first two indices and dark cells denote ones. For the controlled-controlled-$Z$ gate (CCZ), subtracting the first term modulo two increases the number of ones from 6 to 14. The other six columns of the factor matrix $F$ (\textbf{c}) bring the residual to zero. On three qubits all seven factors are required, in any order. With an idle fourth qubit, $\mathrm{CCZ}\otimes I$ admits both seven- and eight-factor decompositions without gadgets, so a zero residual does not establish minimality. \textbf{c,} The seven factors reproduce the signature of $\mathrm{CCZ}|\mathbf x\rangle=(-1)^{x_1x_2x_3}|\mathbf x\rangle$. Applying a positive T phase to each parity gives $U_F\neq\mathrm{CCZ}$. The Clifford correction $K=Z_1Z_2Z_3\,\mathrm{CZ}_{12}\mathrm{CZ}_{13}\mathrm{CZ}_{23}$ gives $KU_F=\mathrm{CCZ}$, where $\mathrm{CZ}$ denotes controlled-$Z$.}
\label{fig:structured-search}
\end{figure}

Reducing the number of costly gates can be formulated as a mathematical search. In fault-tolerant computing, Clifford gates~\cite{aaronson2004improved} such as CNOT are comparatively cheap, whereas each T gate can consume a magic state, an auxiliary state that is prepared separately~\cite{bravyi2005universal,heyfron2018efficient}. In a circuit of CNOT and T gates, each T gate applies a phase of $\pi/4$ when a particular subset of input bits has odd parity (Fig.~\ref{fig:structured-search}a). Each such parity contributes one term to the binary signature tensor~\cite{heyfron2018efficient,ruiz2025},
\begin{equation}
\mathcal T=\sum_{r=1}^{R}\mathbf u^{(r)}\otimes\mathbf u^{(r)}\otimes\mathbf u^{(r)}.
\label{eq:compilation-signature}
\end{equation}
Here $\mathcal T\in\{0,1\}^{n\times n\times n}$, $n$ counts all qubits, including any introduced for Hadamard gates, and the terms are added modulo two. Each nonzero vector, or factor, $\mathbf u^{(r)}\in\{0,1\}^{n}$ selects the bits in one parity. With one T gate per term, a decomposition with fewer terms gives a circuit with fewer T gates.

AlphaTensor-Quantum~\cite{ruiz2025} uses reinforcement learning to search for short decompositions, subtracting one term at a time. A neural network proposes the next term and estimates the reward for completing the decomposition (Fig.~\ref{fig:structured-search}b). The reward can include savings from specialized circuits, or gadgets, for Toffoli and controlled-$S$ gates. A decomposition is valid once the residual is zero, meaning that nothing remains to be subtracted. This holds regardless of the network's choices, but the decomposition need not be the shortest. The target operation can then be recovered by adding Clifford gates (Fig.~\ref{fig:structured-search}c) and, for Hadamard gadgets, measurement-dependent corrections.

The structure that supports learning can also support conventional search. For multiplication in a finite field of 16 elements, AlphaTensor-Quantum lowered the previous best T count from 47 to 39, not counting further savings from specialized circuits~\cite{ruiz2025}. The algebraic method TODD~\cite{heyfron2018efficient} instead creates duplicate terms that cancel modulo two. Used alone, its faster variant FastTODD~\cite{vandaele2025lower} needed more T gates than AlphaTensor-Quantum on nine finite-field multipliers, but the starting point matters. With other starting decompositions, a TODD variant~\cite{khoruzhii2026tensor} matched or lowered all nine AlphaTensor-Quantum counts in its best runs. On 26 further benchmarks, it matched 19 counts and lowered those of the seven circuits that AlphaTensor-Quantum optimized in blocks, although preprocessing differed~\cite{khoruzhii2026tensor}. These 26 results took the equivalent of about 54 hours on one 48-thread processor. For these benchmarks, AlphaTensor-Quantum typically used 7,200 parallel search processes per training experiment, each on a separate tensor processing unit~\cite{ruiz2025}. Total costs cannot be compared directly from these figures.

Training costs can be shared if one model serves many circuits. Modified AlphaTensor-Quantum agents~\cite{zen2026} optimized unseen random circuits of five to eight qubits with no retraining, in about 20~s per circuit on one graphics processor. After the same preprocessing, their mean T counts, including savings from gadgets, were lower than those of TODD at five and six qubits but higher at eight.

LLMs can revise the search program itself. In one study~\cite{fisher2026llm}, LLMs revised programs that search for rules to select among fixed algebraic transformations. The best revised programs matched or lowered the T counts obtained with FastTODD, and a separate check confirmed that the signature tensor was preserved. In another~\cite{gu2026discovering}, LLMs revised programs that generate circuits. In seven of eight tasks, the new circuits used fewer Toffoli gates and qubits than the single baseline reported for each. Some tasks allowed a small probability of failure, and for large input spaces, correctness was assessed only on sampled inputs. In a third study~\cite{shirobokov2026discovering}, LLM agents wrote machine-checked proofs of correctness and cost, so validity rested on the formal specification instead.

\subsection{Discovering codes and encoders}\label{sec:codes}

Learning can also guide the search for quantum error-correcting codes and their encoders, the circuits that prepare the encoded states. The two require separate assessment. A code that corrects every single-qubit error can still be vulnerable to a single fault in its encoder if that fault spreads to several qubits~\cite{chao2018quantum,zen2025faulttolerant}. For the code itself, the Knill--Laflamme condition~\cite{knill1997theory} determines whether a recovery operation exists for a given set of errors, but it does not address the cost or fault tolerance of encoding.

A code and its encoder can also be designed together. An $[[n,k,d]]$ stabilizer code encodes $k$ logical qubits in $n$ physical qubits and is defined by commuting Pauli operators, called stabilizers, that leave every encoded state unchanged. Its distance $d$ is the minimum number of qubits on which a nontrivial logical Pauli operator acts. In one study~\cite{olle2024}, a reinforcement learning agent built the encoder one Clifford gate at a time, choosing each gate based on the current stabilizer generators. Assuming noiseless encoding and directed all-to-all connectivity, the agent found a 32-gate encoder for a code with the known parameters $[[11,1,5]]$, which can correct arbitrary errors on any two qubits. Learning can also modify known codes so that each check acts on few qubits, as in low-density parity-check codes. In a comparison starting from 465 codes, reinforcement learning generally reached this goal with fewer physical qubits than a conventional method, although the latter often increased the code distance~\cite{he2025discovering}.

Preparing an encoded state can account for only part of the cost, because fault tolerance may also require verification. Reinforcement learning can design the preparation and verification circuits together~\cite{zen2025faulttolerant}, using auxiliary qubits to flag harmful errors~\cite{chao2018quantum} so that the preparation can be repeated. With unrestricted connectivity, selected learned designs matched or improved on published counts of two-qubit gates and auxiliary qubits. To prepare logical $|0\rangle$ in the $[[17,1,5]]$ colour code, a later conventional heuristic~\cite{peham2025automated} used 23 CNOTs, compared with 25 in the learned design. Including verification, the complete fault-tolerant circuit built on this heuristic used 71 CNOTs.

From quantum circuits to error-correcting codes, learning contributes mainly by guiding the search for a design and by reusing experience from earlier problems. The computational benefit is often harder to establish than validity, because conventional methods can exploit the same structure and the ranking of methods can change with the search budget or the starting point.

\section{Operating and protecting computation}\label{sec:operat_and_protec_comput}

A verified design stays fixed, but the device that runs it does not. Drift can make earlier control settings less effective, and noise causes errors during the computation. Learning can use measurement records to guide both the adjustment of the settings and the correction of the errors. The central question is whether an improvement in the measured signal also improves the computation.

\subsection{Device characterization and calibration}\label{subsec:calibration}

A model that predicts a device accurately does not necessarily improve its performance. Characterization identifies a device's dynamics and noise~\cite{eisert2020}, whereas calibration seeks control settings that meet a performance target, such as a minimum gate fidelity~\cite{krantz2019quantum}. Conventional calibration already uses dependencies between settings and the time since earlier checks to decide which measurements to repeat~\cite{kelly2018physical}.

Measurements on small circuits can train a noise model that predicts the output distributions of larger circuits. For QAOA~\cite{farhi2014quantum} and variational quantum eigensolver (VQE) circuits~\cite{peruzzo2014variational}, one study~\cite{ji2025dataefficient} used Bayesian optimization to train the gate and readout error parameters on measurements from four to six qubits, separately for each algorithm and processor. On seven to nine qubits, the trained models predicted these distributions more accurately than default noise models based on vendor calibration data, as measured by the mean Hellinger distance~\cite{hellinger1909neue}. Random search achieved much of the same improvement on one processor, suggesting that the gains there depended only partly on the choice of optimizer.

A learned model can be inaccurate where its training data are sparse. On a superconducting chip, a neural network guided the search for operating frequencies~\cite{lu2025frequency}. Its randomly sampled training data poorly represented low-error settings, and at the first settings selected, the measured two-qubit gate error was much higher than predicted. Retraining on measurements at successive settings narrowed the gap. After optimization, the study~\cite{lu2025frequency} reported a slightly lower mean two-qubit gate error than that obtained with a version of the Snake optimizer~\cite{klimov2020snake,klimov2024optimizing}. However, the two methods differed in search procedure and error model, so the comparison does not isolate the contribution of the network.

The success of a calibration is judged by its final goal, rather than by the signal that guides the search. In an experiment on a semiconductor double quantum dot~\cite{schuff2026}, the goal was coherent control of a spin qubit, and one signal that guided the search was Pauli spin blockade, a suppression of the current that depends on the spin configuration. The search combined Bayesian optimization with neural networks and found this signal in all 13 runs on one device. It achieved coherent control in ten of them.

\subsection{Quantum control and adaptive feedback}\label{sec:control}

A gate pulse can be learned directly from the device if an accurate model is unavailable. Model-based gradient methods calculate the pulse from a model Hamiltonian~\cite{khaneja2005optimal}, so errors in the model can carry over to the gate. A Nelder--Mead search~\cite{nelder1965simplex} can instead optimize complete pulses using the fidelity of randomized gate sequences~\cite{kelly2014optimal}. Reinforcement learning can also use measurements taken partway through a pulse. In one experiment~\cite{baum2021experimental}, an agent built a two-qubit gate segment by segment, choosing each segment from the estimated state of the qubits. Because measurement disturbs this state, each estimate used freshly prepared qubits. The finished pulse needed no such measurements and had a lower error than the default calibrated gate. Simulated annealing achieved a similar improvement using only the performance of complete pulses. However, it started from the default pulse, whereas the agent designed its pulse from scratch, leaving the contribution of intermediate measurements unclear.

Earlier measurements can improve a feedback decision if the latest one is ambiguous. In an experiment on qubit initialization~\cite{reuer2023realizing}, a neural network decided after each readout whether to flip the qubit, idle or terminate (Fig.~\ref{fig:learning-use}c). The network ran on a field-programmable gate array (FPGA) to keep the feedback delay short relative to the qubit lifetime. Under strong measurement, a single readout usually identified the state, and the network performed as well as a simple thresholding strategy. Under weak measurement, a network with access to the two preceding rounds needed fewer rounds on average than the thresholding strategy to reach the same initialization error. A network with no such memory did not share this advantage, which suggests that the gain came from the additional information.

\begin{figure}[!tp]
\centering
\includegraphics[width=\textwidth]{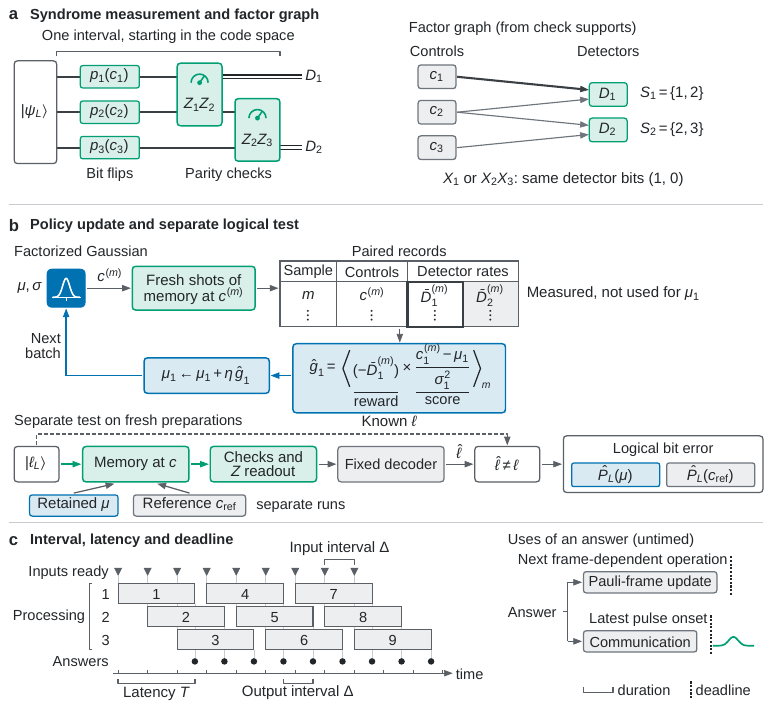}
\caption{\textbf{Learning from error-detection records during operation.} Our three-qubit model (\textbf{a,b}) illustrates the approach of Sivak et al.~\cite{sivak2026}. A separate example (\textbf{c}) relates processing time to feedback deadlines.
\textbf{a,} The memory starts in the code space spanned by $|000\rangle$ and $|111\rangle$. Qubit $i$ flips independently with probability $p_i(c_i)$ set by control $c_i$. The ideal parity checks $Z_1Z_2$ and $Z_2Z_3$ give the error syndrome, with $D_j=1$ for a negative outcome. The factor graph links each detector $j$ to the controls in $S_j$ that can affect it. Both $X_1$ and $X_2X_3$ give $(D_1,D_2)=(1,0)$.
\textbf{b,} Controls $c_i$ are sampled independently from Gaussian distributions with means $\mu_i$ and fixed standard deviations $\sigma_i$. Fresh preparations at each sampled setting $c^{(m)}$ yield the detection-event rates $\bar D_j^{(m)}$. The reward is minus their sum. To update $\mu_1$, we multiply the Gaussian score $(c_1^{(m)}-\mu_1)/\sigma_1^2$ by $-\bar D_1^{(m)}$. Averaging over settings gives an unbiased estimate $\hat g_1$ of the derivative of the expected reward with respect to $\mu_1$. Detector 2 contributes zero on average because $D_2$ is independent of $c_1$. The update $\mu_1\leftarrow\mu_1+\eta\hat g_1$ uses step size $\eta$. Separate trials with known logical bits $\ell$ and a fixed majority decoder compare logical error rates at the retained settings $\mu$ and reference settings $c_{\mathrm{ref}}$.
\textbf{c,} Independent inputs arrive every $\Delta$ and each takes time $T$, with $2\Delta<T\leq3\Delta$. Assigning successive inputs cyclically to three workers returns one answer every $\Delta$ with latency $T$, assuming no queueing or other overhead. A Pauli frame tracks Pauli corrections classically~\cite{knill2005quantum}. Clifford gates preserve their Pauli form, whereas non-Clifford gates can require frame-dependent adaptation~\cite{chamberland2018faulttolerant}. The frame must be updated before the next operation that depends on it. For a conditional pulse, communication must finish before the latest allowed pulse onset. Grey denotes supplied structure, blue learned quantities and green quantum operations and measurements.}
\label{fig:decoder-boundaries}
\end{figure}

Logical errors in a quantum memory can be too rare to guide its tuning~\cite{sivak2026}. Detection events are more frequent and can be used instead. Each occurs when a parity of measurement outcomes (a detector) differs from its fault-free value~\cite{higgott2025}. In the three-qubit bit-flip code (Fig.~\ref{fig:decoder-boundaries}a), one flip can trigger an event, whereas majority recovery fails only if at least two qubits flip. If each qubit flips independently with probability $p=1\%$ per interval, an ideal check registers an event with probability $P_D=2p(1-p)\approx2\%$. The logical failure probability is only $P_L=3p^2-2p^3\approx0.03\%$. For $0<p<1/2$, reducing $p$ lowers both probabilities. Yet if the three flip probabilities change from $(0,p,0)$ to $(p/2,0,p/2)$, each event probability halves while the logical failure probability rises from zero to $p^2/4$.

Many controls can be tuned together because each detector depends on only some of them. Detection-event rates have guided Nelder--Mead tuning in a repetition code implemented on nine qubits~\cite{kelly2016adept}. With more controls, fluctuations in unaffected detectors can obscure the effect of each adjustment. On the Willow processor, reinforcement learning tuned more than a thousand controls together, using a map that linked each detector $j$ to the set $S_j$ of controls that could affect it~\cite{sivak2026}. As a simplified model of this approach~\cite{sivak2026}, consider independent Gaussian controls $c_i$ with means $\mu_i$ and fixed variances $\sigma_i^2>0$. Let $r_j(c)$ denote minus the expected event rate of detector $j$. In a stationary environment, the policy gradient~\cite{Williams1992Simple} is
\begin{equation}
\frac{\partial}{\partial\mu_i}\mathbb E_c\!\left[\sum_j r_j(c)\right]
=\mathbb E_c\!\left[\sum_{j:\,i\in S_j}r_j(c)\frac{c_i-\mu_i}{\sigma_i^2}\right].
\label{eq:s4-local-steering}
\end{equation}
For $i\notin S_j$, the contribution averages to zero because $r_j(c)$ does not depend on $c_i$ (Fig.~\ref{fig:decoder-boundaries}b). Omitting these terms preserves the gradient and can reduce the noise in its estimate. However, unmodelled crosstalk can bias the gradient estimate if the map omits a relevant control.

Fewer detection events can also mean more missed faults, so validity rests on the logical error rate. On Willow, separate trials confirmed a further reduction of about 20\% after conventional calibration and expert tuning for distance-5 surface and colour codes~\cite{sivak2026}. Under injected drift in the surface code, updating the controls between runs lowered the mean logical error rate by 24\% relative to fixed settings. Reweighting the decoder afterwards with logical error rates from stored records increased this reduction to 31\%~\cite{sivak2026}. In simulations of a sudden miscalibration, conventional SPSA converged more slowly as the surface-code distance increased. A locality-aware variant reached detection-event rates comparable to or lower than those of a reimplemented reinforcement learning controller given the same map~\cite{gong2026provably}. Logical error rates were not compared.

\subsection{Decoding quantum errors}\label{sec:decoding}

Even after tuning, errors can flip a binary logical outcome. The decoder infers whether this has happened, although the same detection record can arise in either case (Fig.~\ref{fig:decoder-boundaries}a). Let a fault pattern $e$ occur with probability $P(e)$ and produce the record $D(e)$, with $L(e)=1$ if it flips the outcome and $L(e)=0$ otherwise. If missed flips and false alarms cost the same, the optimal decision for a record $d$ of nonzero probability is~\cite{bravyi2014efficient}
\begin{equation}
\ell_*(d)\in\underset{\ell\in\{0,1\}}{\operatorname{argmax}}\;
\sum_{\substack{e:\,D(e)=d\\L(e)=\ell}}P(e),
\label{eq:s4-logical-decision}
\end{equation}
where the sum includes every compatible pattern with logical effect $\ell$. Suitably weighted minimum-weight perfect matching instead selects a single most probable pattern if faults are independent and each flips at most two detectors~\cite{higgott2025}. However, several less probable patterns can together favour the opposite decision.

Neural decoders learn this decision from labelled records instead of summing over fault patterns~\cite{bausch2024learning}. Labelled records come from simulation or from memory experiments in which the stored bit is known~\cite{google2023suppressing}. For the Sycamore processor, 20 AlphaQubit networks were independently pretrained on up to two billion simulated examples each and combined in an ensemble~\cite{bausch2024learning}. After pretraining on simulations from the noise model that also supplied the prior for a tensor-network decoder~\cite{bravyi2014efficient}, the ensemble agreed with that decoder in logical error rate within uncertainty at distance 5. After fine-tuning on a subset of the experimental records used to fit this noise model, it achieved lower rates on held-out records than both the tensor-network decoder and correlated matching~\cite{fowler2013optimal}.

On two Willow processors, learning contributed to both sides of a decoder comparison~\cite{google2025quantum}. The neural decoder was fine-tuned on processor data, and reinforcement learning~\cite{sivak2024priors} calibrated the error probabilities used by Libra~\cite{jones2024improved}, a decoder that combines the solutions of many matching decoders. On the 105-qubit processor, the neural decoder achieved lower logical error rates than Libra at distances 3, 5 and 7. At distance 7, the rates were $(0.143\pm0.003)\%$ and $(0.171\pm0.003)\%$ per cycle, respectively. On the 72-qubit processor, the distance-5 error bars overlapped.

Information beyond the detection events can also improve decoding. In a neutral-atom memory~\cite{bluvstein2025fault}, final readout revealed which atoms were lost but not when. After four surface-code rounds with no postselection, the ratio of distance-3 to distance-5 logical error rates per round, a measure of error suppression, rose from $1.24\pm0.05$ to $1.69\pm0.08$ once a most-likely-error decoder accounted for the losses. Combining its confidence estimates with those of a neural ensemble that also used this information raised the ratio to $2.14\pm0.13$.

During a computation, a decoder needs to keep pace with the measurements and deliver each decision before the operation that depends on it (Fig.~\ref{fig:decoder-boundaries}c). A classical Pauli frame tracks corrections through Clifford gates~\cite{knill2005quantum}, but a non-Clifford gate may require the updated frame~\cite{chamberland2018faulttolerant}. AQ2-RT~\cite{senior2026}, a compact version of a larger neural decoder, averaged less than 1~\textmu s per surface-code cycle up to distance 11 on a commercial accelerator. The delay from the last input to its prediction was typically below 500~\textmu s, excluding physical readout and communication. In simulations at 0.15\% circuit-level noise, its logical error rate at distance 11 was nearly twice that of the larger decoder but below that of a real-time matching decoder. Resource estimates often assume a reaction time of 10~\textmu s, and a later neural decoder designed for a single FPGA is reported to reach a latency of about 20~\textmu s at distance 19~\cite{jin2026scaling}.

The accuracy gains of neural decoders were measured on stored or simulated records, where no deadline applies. In a distance-3 surface-code experiment~\cite{yang2026}, a neural decoder on an FPGA closed the feedback loop. The feedback pulse started 550~ns after the readout pulse ended, and logical error rates were comparable to those of offline matching. In an eight-qubit stability experiment~\cite{caune2026}, a conventional Collision Clustering decoder enabled a conditional $X$ gate an average of 9.6~\textmu s after the final readout of nine measurement rounds.

From calibration to decoding, learning contributes mainly by using measured or simulated records where models are incomplete or too costly to solve. Higher accuracy alone does not establish a computational benefit, which also depends on the resources used and, during a computation, on meeting the deadline.

\section{Inferring quantum outputs}\label{sec:infer_quantum_outputs}

After a computation ends, its measurement records determine which questions can still be answered. Learning can extract more from these records, and earlier measurements can sometimes replace new ones. Validity then depends on the intended target, because a model that reproduces an error mitigation procedure exactly also inherits its bias relative to the ideal expectation value.

\subsection{Readout and state reconstruction}

A better decision rule can extract more from the same measurement record. If a superconducting qubit relaxes during readout, a single voltage trace can contain signatures of both $|1\rangle$ and $|0\rangle$~\cite{magesan2015}. Assignment fidelity measures how often a classifier identifies the intended preparation, weighting the two states equally. On the same traces, accounting for correlations between voltage samples raised the assignment fidelity of linear discriminant analysis from 95.9\% to 97.0\%~\cite{magesan2015}. Support-vector machines~\cite{cortes1995support,willsch2020support} with linear and nonlinear decision boundaries reached 97.5\% and 98.2\%, respectively~\cite{magesan2015}. Yet no decision rule can use measurement records alone to distinguish states with identical measurement statistics. Measurements in random bases can tell them apart, and classical shadows use a prescribed inversion of such data to estimate many observables~\cite{huang2020predicting}.

Prior knowledge can replace some of the missing information. For a pure state, the probability $p(s)$ of measuring spin configuration $s$ determines the amplitude magnitude $\sqrt{p(s)}$ but leaves its phase undetermined. In spin-chain simulations~\cite{Torlai2018}, a neural network recovered correlations and entanglement entropies by learning $p(s)$ alone, because the ground-state amplitudes were known to be real and non-negative in the chosen basis. If such knowledge is unavailable, measurements in other bases can reveal the relative phases.

\subsection{Learning for quantum error mitigation}

Noise can bias even a suitable measurement, and repeating the circuit reduces only the sampling uncertainty. Quantum error mitigation~\cite{cai2023quantum} seeks to reduce this bias before full fault-tolerant error correction is available. Clifford data regression (CDR)~\cite{czarnik2021} learns a linear correction from noisy and classically computed ideal expectation values for near-Clifford variants of the target circuit. The correction relies on similar noise responses across circuits. A more efficient version~\cite{czarnik2025efficient} selects training circuits with a wider range of ideal values and enforces a symmetry of the target state. In a six-qubit XY-chain experiment with total budgets of about $3\times10^4$ to $3\times10^5$ shots, it reduced the combined training and target shot count by up to a factor of ten relative to standard CDR at comparable mean absolute error.

Probabilistic error cancellation~\cite{temme2017error} can combine measurements from circuits with different Pauli insertions, giving each choice $\alpha$ of insertions a signed weight $q_\alpha$. These weights can be learned from Clifford variants of the circuit~\cite{strikis2021}. By linearity, weights that recover the ideal expectation for every choice of single-qubit Clifford gates also do so for arbitrary single-qubit gates if the noise and the rest of the circuit remain fixed. In simulations with correlated noise, learned weights outperformed corrections based on local tomography that missed the correlations, at equal shot counts per test circuit~\cite{strikis2021}. The weights also affect the sampling cost, which at fixed statistical precision can grow with the square of $\sum_\alpha|q_\alpha|$.

If ideal values are unavailable, an existing mitigation procedure (the teacher) can supply the training labels. Zero-noise extrapolation (ZNE)~\cite{temme2017error,li2017efficient,cai2023quantum} estimates the zero-noise limit from measurements at several noise strengths. In an experiment on the time evolution of a 100-qubit transverse-field Ising chain~\cite{liao2024machine}, random forests used circuit features and fresh measurements at a single noise strength to reproduce ZNE with readout-error mitigation. For non-Clifford circuits, the reported residuals measured agreement with ZNE rather than with the ideal values. For a known product input, each ideal single-qubit expectation value after up to ten Trotter steps could be computed exactly by classically simulating at most 21 qubits. Even ideal labels do not guarantee success. In separate simulations with coherent over-rotations, models trained on ideal values from shallow circuits did not mitigate errors on deeper circuits, and digital ZNE also deteriorated~\cite{liao2024machine}.

Reusing a trained model saves measurements once the savings on new circuits offset the cost of training. In the Ising example, ZNE used two noise strengths per circuit, whereas the model used both only for its 100 training circuits. At equal shots per setting, it breaks even at 200 new circuits. For 400 new circuits, it takes 600 combinations of circuit and noise strength, compared with 800 for ZNE alone, excluding validation measurements~\cite{liao2024machine}.

Learning does not remove the fundamental limits of mitigation, because noise can make states with different ideal expectation values difficult to distinguish. Suppose that every qubit depolarizes independently at a fixed positive rate after each layer, that the operations between layers preserve the maximally mixed state and that a protocol accesses the input state only through noisy outputs. If two ideal outputs differ in the same expectation value by more than twice the allowed error, the number of samples needed at fixed width, accuracy and success probability above $1/2$ grows at least exponentially with depth~\cite{takagi2023universal}. Under these noise and input-access assumptions, high-confidence estimation of all ideal single-qubit $Z$ expectations to fixed additive error below $1/2$ requires superpolynomially many noisy copies for some $n$-qubit circuits of depth $\operatorname{poly}(\log\log n)$ with unrestricted connectivity~\cite{quek2024exponentially}. These bounds do not rule out more efficient mitigation for particular input states and observables.

\subsection{Predicting properties of quantum systems}

Learning can also replace some new measurements. A model trained on earlier experiments can predict mean measurement outcomes for new input states that are never run through the quantum device~\cite{huang2023} (Fig.~\ref{fig:learning-use}d). For a fixed unknown process $\mathcal{E}$ on $n$ qubits, the output expectation of an observable $O$ is a weighted sum of Pauli expectation values on the input state. The model estimates the weights, which are the Pauli coefficients of $\mathcal{E}^\dagger(O)$, from Pauli measurements on the outputs of random product-state probes. For bounded-norm $O$ and input ensembles invariant under single-qubit Clifford gates, terms acting on many qubits contribute little on average and can be omitted. For bounded-norm sums of few-body terms with bounded participation per qubit, sample size and runtime are bounded by $n^{\mathcal{O}(\log(1/\epsilon))}$ for mean-squared error $\epsilon$~\cite{huang2023}. This guarantee averages over such input ensembles and assumes exact input expectations, which may themselves require measurements.

With the input state and circuit layout fixed, a classical surrogate can learn to predict expectations at new gate angles~\cite{schreiber2206classical,liao2026surrogates}. If terms involving few angles dominate the response, a surrogate can approximate it with fewer coefficients. In a six-qubit Ising experiment~\cite{liao2026surrogates}, a surrogate trained on 20,000 shots selected angles for a VQE. Over five runs, the measured energy at these angles differed from the ground-state energy by $9\%$ of the spectral width on average, compared with $21\%$ and a larger spread after conventional optimization using 88 million shots for gradient evaluations. The surrogate's total excludes verification and later fine-tuning. The structure that eases learning can also facilitate direct classical calculation~\cite{cerezo2025does}, which is therefore a natural baseline for such surrogates.

\begin{figure}[!tp]
\centering
\includegraphics[width=\textwidth]{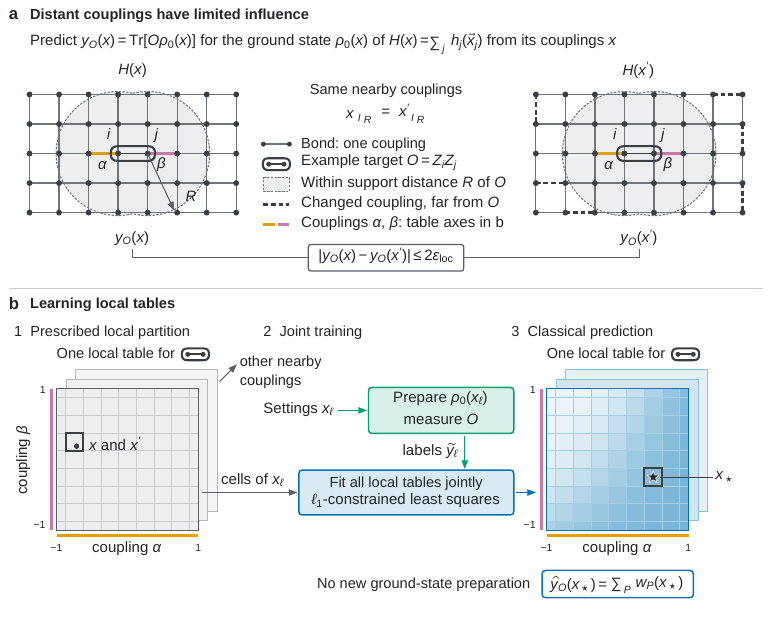}
\caption{\textbf{Learning local ground-state properties.} Our schematic uses local lookup tables to illustrate the indicator-feature model in Ref.~\cite{lewis2024improved}. \textbf{a,} The label provider estimates $y_O(x)=\mathrm{Tr}[O\rho_0(x)]$ for the observable $O=Z_i Z_j$ on a fixed bond. Here $\rho_0(x)$ is the normalized ground-space projector of $H(x)=\sum_j h_j(\vec x_j)$ for $x\in[-1,1]^m$. In fixed spatial dimension, the interaction range, participation per site, local parameter counts, interaction norms and first derivatives are bounded. The spectral gap has a positive size-independent lower bound throughout the box. A function of the couplings $x_{I_R}$ within distance $R$ of $O$ approximates $y_O$ uniformly to $\epsilon_{\mathrm{loc}}$ for a tolerance-dependent $R$. Changing only more distant couplings (dashed bonds), from $x$ to $x'$, changes the target by at most $2\epsilon_{\mathrm{loc}}$. \textbf{b,} The fit receives the geometry, settings and scalar labels, with the identity of the target bond withheld. Tables for candidate local Pauli operators $P$ are fitted jointly by $\ell_1$-constrained least squares. The plotted slice varies $\alpha$ and $\beta$ near one candidate bond, holding other nearby couplings fixed. The shading represents illustrative table entries. Each query selects one cell per table. The selected weights sum to the prediction and need not represent separate physical contributions. The bound in the text counts independent labelled settings drawn from the query distribution. It gives no guarantee for a particular $x_\star$. Grey denotes supplied structure, blue learned quantities and green quantum operations and measurements.}
\label{fig:inference-targets}
\end{figure}

Physical locality can simplify learning by making ground-state correlations between neighbouring spins insensitive to distant couplings~\cite{huang2022provably,lewis2024improved} (Fig.~\ref{fig:inference-targets}). A trained model can then predict $\operatorname{Tr}[O\rho_0(x)]$ from the Hamiltonian parameters $x$ with no further ground-state preparation. Here $\rho_0(x)$ is the normalized ground-space projector and $O$ is a fixed bounded-norm sum of geometrically local terms. At fixed confidence, $\log n\,2^{\operatorname{polylog}(1/\epsilon)}$ independent labelled parameter settings suffice for mean-squared error $\epsilon$ averaged over the common training and query distribution~\cite{lewis2024improved}. The guarantee assumes known geometry in a fixed spatial dimension, uniform locality and smoothness bounds, sufficiently accurate labels and fitting, and a positive size-independent spectral gap throughout the parameter box. Under a standard complexity assumption, no efficient classical algorithm can achieve this average accuracy for all such two-dimensional Hamiltonian families from the Hamiltonian alone, but in the hard instances preparing the ground states is itself NP-hard~\cite{huang2022provably}. Accuracy on average also does not guarantee accuracy at a setting chosen by an optimizer, because selection can favour settings whose energies are underestimated by chance. A related bias can arise when the same classical shadows are used to select and estimate an observable~\cite{huang2026adaptive}.

From qubit readout to ground-state prediction, learning contributes mainly by extracting more from existing measurements and by reusing them to answer related questions. The reliability of a prediction depends on the intended target and on the conditions represented in the training data, so independent measurements remain valuable when a prediction guides a decision.

\section{Computational benefit of learning}\label{sec:computati_benefit_of_learn}

Learned methods have found circuits with fewer gates~\cite{li2024quarl} and lowered logical error rates~\cite{sivak2026}. In the examples reviewed here, it is less clear whether learning outperforms competitive alternatives once all costs are counted. One reason is that a gain over one conventional method may disappear against a stronger one. Algebraic search has matched or improved on many T counts found by reinforcement learning~\cite{ruiz2025,vandaele2025lower,khoruzhii2026tensor} and has since been refined with LLMs~\cite{fisher2026llm}. Another reason is the cost of training. Reuse can repay it if a verified circuit runs many times or a predictor answers many similar queries, although drift can shorten the useful lifetime of a trained decoder.

Even for a clear gain, attribution is a separate question, because better information can also improve a conventional method. In qubit readout, the information was fixed, and a nonlinear decision boundary improved assignment fidelity on the same voltage traces~\cite{magesan2015}. In a neutral-atom memory, information about which atoms were lost improved a conventional most-likely-error decoder whose error probabilities had been fitted to separate data~\cite{bluvstein2025fault}. If the records do not contain the necessary information, however, no decision rule can recover it from them.

A decoder need not identify the noise process if all processes consistent with the syndrome statistics share an optimal recovery. A quantum memory model illustrates the opposite case~\cite{morales2026memory}. All seven qubits of a Steane code~\cite{steane1996error} undergo the same weak $X$ rotation in each interval. Its unbiased random sign is either fixed throughout a run or redrawn independently each time. With ideal checks and minimum-weight $X$ corrections after every interval, both models give identically distributed syndrome records, so no learner can distinguish them from these records alone. Yet a fixed sign lets residual logical rotations accumulate, so at some storage times no single final recovery maximizes entanglement fidelity for both models.

There are two ways around this limit. The first is to change the experiment. In separate calibration runs, delaying the first check until after two intervals can reveal the difference, because independently redrawn signs cancel half the time. The second is to change the computation so that this information becomes unnecessary. As in randomized compiling~\cite{wallman2016noise}, an independent, uniformly random Pauli operation on each qubit precedes every interval and is undone afterwards. With ideal pulses and the choices discarded, both models reduce to the same independent bit flips and share an optimal recovery. Depending on the rotation angle and storage time, the resulting fidelity can exceed or fall below the optimum for the original circuit with a known noise model~\cite{morales2026memory}. A related strategy has been demonstrated on Willow. Alternating each qubit between data and measurement roles allows periodic resets to suppress leakage into higher energy levels without first identifying which qubits have leaked, at the cost of additional qubits~\cite{eickbusch2025dynamic,google2026resolving}.

Learning can improve decisions or lower their cost. Once a decision rule reaches the highest accuracy that the available information allows, further gains in accuracy come only from better information or a changed computation.

\section{Outlook}\label{sec:outlook}

A quantum computation can be designed both to answer the question at hand and to inform future computations. These aims may favour different choices. A circuit optimizer could devote part of its search budget to transformations unlikely to shorten the current circuit, because even unsuccessful attempts could help it learn which ones to try on related circuits.

In continuous operation, a quantum processor needs to adapt to drift while preserving the encoded information. Adjusting the controls can change the noise a decoder interprets, motivating joint adaptation of controls and decoder weights. One approach to classical recursive state estimation~\cite{ji2026repairability} uses an independent residual check to choose between a learned correction and a verified fallback. Measurements on separately prepared logical states could serve a similar purpose. Learned adaptation would show a computational benefit if it gave a running computation a lower logical error rate than the best conventional methods at comparable cost and under the same deadline. Yet as logical failures become rarer, the processor may drift again before enough evidence accumulates to confirm an improvement.

Quantum measurements may reveal their full scientific value long after an experiment has ended. Two theories of a material might predict the same magnetization but different correlations between neighbouring spins along the measured axis. An experiment designed to measure magnetization could later help distinguish them if individual spin outcomes were recorded together in each run. Measurement records can already yield estimates of many observables~\cite{huang2020predicting} or guide searches for solutions to related problems~\cite{self2021sharing}. Learning could help decide which measurements to make and which data to retain for questions yet to be asked.

The information required to perform a quantum computation is itself a matter of design. Learning could help identify which uncertainties to resolve and which to make inconsequential by changing the computation. Progress may come both from extracting more information from each experiment and from designing quantum computations that run reliably with less information. A quantum computer that is too complex to simulate may then still be understood well enough to be trusted.

\backmatter

\bmhead{Acknowledgements}

Y.J. and D.W. acknowledge support from the project Entwicklungspartnerschaft Ionenfallen-Quantencomputer in NRW (EPIQ), funded by the Ministerium für Kultur und Wissenschaft des Landes Nordrhein-Westfalen (MKW NRW).
D.W. acknowledges support from the project QEC4QEA that has received funding from the European High Performance Computing Joint Undertaking (EuroHPC JU) under Grant Agreement No 101194322, and from the project Q-Neko that has received funding from the EuroHPC JU under Grant Agreement No 101241875, and from the project Jülich UNified Infrastructure for Quantum Computing (JUNIQ) that has received funding from the German Federal Ministry of Education and Research (BMBF) and the Ministry of Culture and Science of the State of North Rhine-Westphalia. M.R. acknowledges support from the Dieter Schwarz Foundation through the Fraunhofer Heilbronn Research and Innovation Center Applied Quantum AI.


\bibliography{sn-bibliography}

\end{document}